\documentclass[aps,prl,twocolumn,amsmath,amssymb,aps,superscriptaddress,natbib]{revtex4-2}
\usepackage{overpic}
\usepackage{graphicx}
\usepackage{dcolumn}
\usepackage{bm}
\usepackage{color}

\begin{document}
\title{Optical Vortex Control of Spin Polarization in Laser Wakefield Acceleration}
\author{Jia Wang}
\affiliation{State Key Laboratory of Ultra-intense Laser Science and Technology, Shanghai Institute of Optics and Fine Mechanics (SIOM), Chinese Academy of Sciences, Shanghai, China}

\author{Wentao Wang}
 \email[Author of correspondence: ]{wwt1980@siom.ac.cn}
\affiliation{State Key Laboratory of Ultra-intense Laser Science and Technology, Shanghai Institute of Optics and Fine Mechanics (SIOM), Chinese Academy of Sciences, Shanghai, China}

\author{Song Li}
 \email[Author of correspondence: ]{lisong@siom.ac.cn}
\affiliation{State Key Laboratory of Ultra-intense Laser Science and Technology, Shanghai Institute of Optics and Fine Mechanics (SIOM), Chinese Academy of Sciences, Shanghai, China}
\author{Ke Feng}
\affiliation{State Key Laboratory of Ultra-intense Laser Science and Technology, Shanghai Institute of Optics and Fine Mechanics (SIOM), Chinese Academy of Sciences, Shanghai, China}
\author{Gaojie Zeng}
\affiliation{State Key Laboratory of Ultra-intense Laser Science and Technology, Shanghai Institute of Optics and Fine Mechanics (SIOM), Chinese Academy of Sciences, Shanghai, China}
\author{Kangnan Jiang}
\affiliation{State Key Laboratory of Ultra-intense Laser Science and Technology, Shanghai Institute of Optics and Fine Mechanics (SIOM), Chinese Academy of Sciences, Shanghai, China}
\author{Hai Jiang}
\affiliation{State Key Laboratory of Ultra-intense Laser Science and Technology, Shanghai Institute of Optics and Fine Mechanics (SIOM), Chinese Academy of Sciences, Shanghai, China}
\author{Yanjie Ge}
\affiliation{State Key Laboratory of Ultra-intense Laser Science and Technology, Shanghai Institute of Optics and Fine Mechanics (SIOM), Chinese Academy of Sciences, Shanghai, China}
\author{Shixia Luan}
\affiliation{Ningbo Key Laboratory of Optoelectronic Information Perception Technology, School of Electronic and Information Engineering, Ningbo University of Technology, Ningbo, China}
\author{Ruxin Li}
\affiliation{School of Physical Science and Technology, ShanghaiTech University, Shanghai, China}

\date{\today}

\begin{abstract}
Spin depolarization during injection poses a major challenge to generating highly polarized, high-charge electron beams in laser wakefield accelerators. We show that a weak Laguerre–Gaussian pulse superimposed on a Gaussian driver can substantially suppress depolarization by controlling the orbital dynamics of sheath electrons. Laser interference breaks the cylindrical symmetry of the wake and induces azimuthal electron motion. The resulting modification of electron trajectories is accompanied by enhanced acceleration and reduced spin precession near the rear of the plasma bubble. Consequently, electrons undergo less spin rotation following spin reversal, preserving a high degree of spin alignment. Quasi-three-dimensional particle-in-cell simulations demonstrate a doubling of beam polarization from approximately \(40\%\) to \(80\%\), while maintaining nanocoulomb-level charge, percent-level energy spread, and a brightness exceeding \(10^{15}\,\mathrm{A\,\cdot m^{-2}}\) per \(0.1\%\) bandwidth. The same scheme also enables control over the transverse structure and orbital angular momentum of the injected bunch.
\end{abstract} 

\maketitle
Laser wakefield acceleration (LWFA)~\cite{TTajimaPRL1979}
offers accelerating gradients orders of magnitude higher
than those of conventional radio-frequency accelerators
and can produce ultrashort electron bunches with
kiloampere peak currents~\cite{EmmaPRL2025,Wang-nature2021,
EsareyRMP2009}. Combining these properties with high spin
polarization would open new opportunities for spin-dependent
scattering experiments in nuclear and high-energy physics
and for probing electromagnetic fields in
plasmas~\cite{Reichwein_2025,Danielson2015,Shiltsev2021,
Gong2021,Gong2023}. While polarized electron beams are
routinely produced in conventional accelerators
~\cite{Sokolov1967,SUN2010,Hernandez2016}, preserving
spin polarization during injection in LWFA remains
challenging, particularly at high bunch charge.
In the nonlinear regime, electrons expelled by the laser
traverse strong, spatially varying electromagnetic fields
before being trapped at the bubble rear~\cite{Wen2016}.
Differences in their trajectories and acceleration histories
lead to a spread in spin rotations that reduces the bunch
polarization.

Proposed approaches to mitigating depolarization include
laser and wakefield shaping~\cite{Wu_2019,Fan_2022,Yin2025},
injection control~\cite{Yin__2024,Yin2025,GongMRE2023,
SunPRL2024}, and spin filtering~\cite{WuPRA2020}.
In situ injection of polarized electrons has also been
proposed for beam-driven plasma wakefields
~\cite{NiePRL2021}. In Gaussian-driven LWFA, injection
induced by laser self-defocusing~\cite{WJPRAB2023} can
produce high-charge bunches with low emittance and small
relative energy spread. The approximate cylindrical
symmetry of the wake confines sheath electron motion
predominantly to the radial and longitudinal directions.
Breaking this symmetry offers an additional degree of
freedom for controlling electron trajectories and the
local fields governing spin precession.

Structured laser pulses carrying orbital angular momentum
(OAM) provide a natural means of tailoring plasma
wakefields. Laguerre--Gaussian (LG) pulses can drive
annular wakefields and produce hollow electron
bunches~\cite{VieiraPRL2014}, while superposed LG modes
can induce rotating wakefields and helical electron
motion~\cite{Martins2019}. Twisted wakefields driven by
light springs can generate relativistic electron bunches
carrying substantial OAM~\cite{VieiraPRL2018,LiuHPL2026}.
Recent experiments have demonstrated distinct electron
beamlets in OAM-driven LWFA~\cite{Qian2026}.
The potential of structured wakefields for simultaneously
controlling electron spin polarization and orbital
dynamics remains largely unexplored.

\begin{figure}
    \centering
    \begin{overpic}[width=0.48\textwidth]{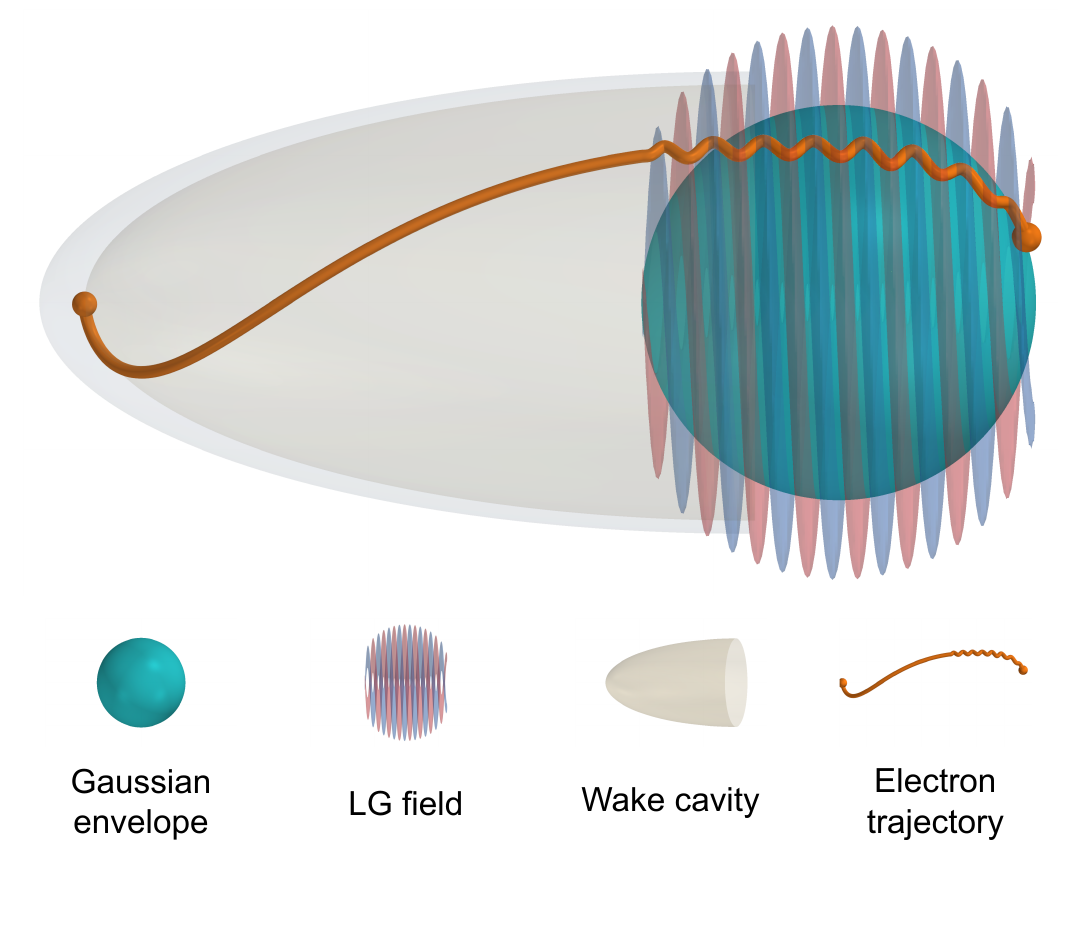}
    \end{overpic}
    \caption{\label{fig:scheme} Schematic of interference-assisted
    control of electron spin and orbital dynamics. A Gaussian
    driver (cyan, phase not shown) copropagates with an LG
    pulse (red and blue indicating the optical phase).
    Their interference breaks the azimuthal symmetry of
    the wake and modifies the sheath electron trajectories
    and spin evolution.}
\end{figure}

In this Letter, we demonstrate optical control of spin
evolution and OAM during electron injection by
superimposing a phase-coherent LG pulse on a Gaussian
driver [Fig.~\ref{fig:scheme}]. Laser interference
introduces a nonaxisymmetric ponderomotive force that
modifies the sheath electron trajectories and local
wakefields. For a weak LG perturbation, the resulting
changes in acceleration and spin precession suppress
further spin rotation following the initial reversal.
Quasi-three-dimensional particle-in-cell simulations
show that the bunch polarization increases from
approximately $40\%$ to $80\%$, while retaining
nanocoulomb-level charge, percent-level energy spread,
and a brightness above $10^{15}\,\mathrm{A/m^2/0.1\%BW}$.
At higher LG amplitudes, bubble deformation and
azimuthally selective injection enable the generation
of polarized electron bunches with tunable transverse
structure and a mean OAM reaching $10^7\hbar$ per
electron.

Throughout this work, time, length, and momentum are
normalized to $\omega_p^{-1}$, $c/\omega_p$, and $m_ec$,
respectively, where
$\omega_p=\sqrt{n_pe^2/(\epsilon_0m_e)}$ is the plasma
frequency and $n_p$ is the background plasma density.
Electric and magnetic fields are normalized to
$m_ec\omega_p/e$ and $m_e\omega_p/e$, while charge
and current densities are normalized to $en_p$ and
$en_pc$, respectively.

The electron spin evolves according to the
Thomas--Bargmann--Michel--Telegdi (T-BMT) equation,
$\dot{\mathbf{s}}=\boldsymbol{\Omega}\times\mathbf{s}$
~\cite{Mane_2005,LiuPRAB2023,Guo_2026}, where
$\mathbf{s}$ is the unit spin vector and
$\boldsymbol{\Omega}$ is the spin-precession frequency,
\begin{align}
  \boldsymbol{\Omega}
  &=
  \left(a_e+\frac{1}{\gamma}\right)\mathbf{B}
  -\frac{a_e\gamma}{\gamma+1}
  (\boldsymbol{\beta}\cdot\mathbf{B})
  \boldsymbol{\beta}
  \notag\\
  &\quad-
  \left(a_e+\frac{1}{\gamma+1}\right)
  \boldsymbol{\beta}\times\mathbf{E}.
\end{align}
Here $a_e=(g_e-2)/2\simeq1.16\times10^{-3}$ is the
electron magnetic moment anomaly,
$\boldsymbol{\beta}=\mathbf{v}/c$, and
$\gamma=(1-\beta^2)^{-1/2}$.
In the local cylindrical basis, the spin components
obey
\begin{align}
  \dot{s}_r
  &=\Omega_\theta s_z
  -(\Omega_z-\dot{\theta})s_\theta,
  \notag\\
  \dot{s}_\theta
  &=(\Omega_z-\dot{\theta})s_r
  -\Omega_r s_z,
  \notag\\
  \dot{s}_z
  &=\Omega_r s_\theta-\Omega_\theta s_r,
  \label{eq:spin}
\end{align}
where $\dot{\theta}=\beta_\theta/r$ accounts for the
rotation of the cylindrical basis.

In an approximately axisymmetric Gaussian-driven wake,
spin precession along the bubble sheath is dominated
by the azimuthal component $\Omega_\theta$
~\cite{SunPRL2024}. Neglecting the small anomalous
magnetic moment contribution,
\begin{equation}
  \Omega_\theta\simeq
  \frac{B_\theta}{\gamma}
  -\frac{\beta_z E_r-\beta_r E_z}{\gamma+1}.
\end{equation}
For an initially longitudinally polarized electron
undergoing predominantly azimuthal spin precession
in a fixed meridional plane,
$s_z(t)\simeq\cos\Phi_\theta(t)$, where
$\Phi_\theta(t)=\int_{t_0}^{t}\Omega_\theta(t')\,dt'$
is the accumulated precession angle.
A nearly complete spin reversal occurs when
$|\Phi_\theta|\simeq\pi$. Continued precession
rotates the spin away from $-z$, and variations in
the accumulated rotation among electrons reduce
the bunch polarization.

\begin{figure}
    \centering
    \begin{overpic}[width=0.48\textwidth]{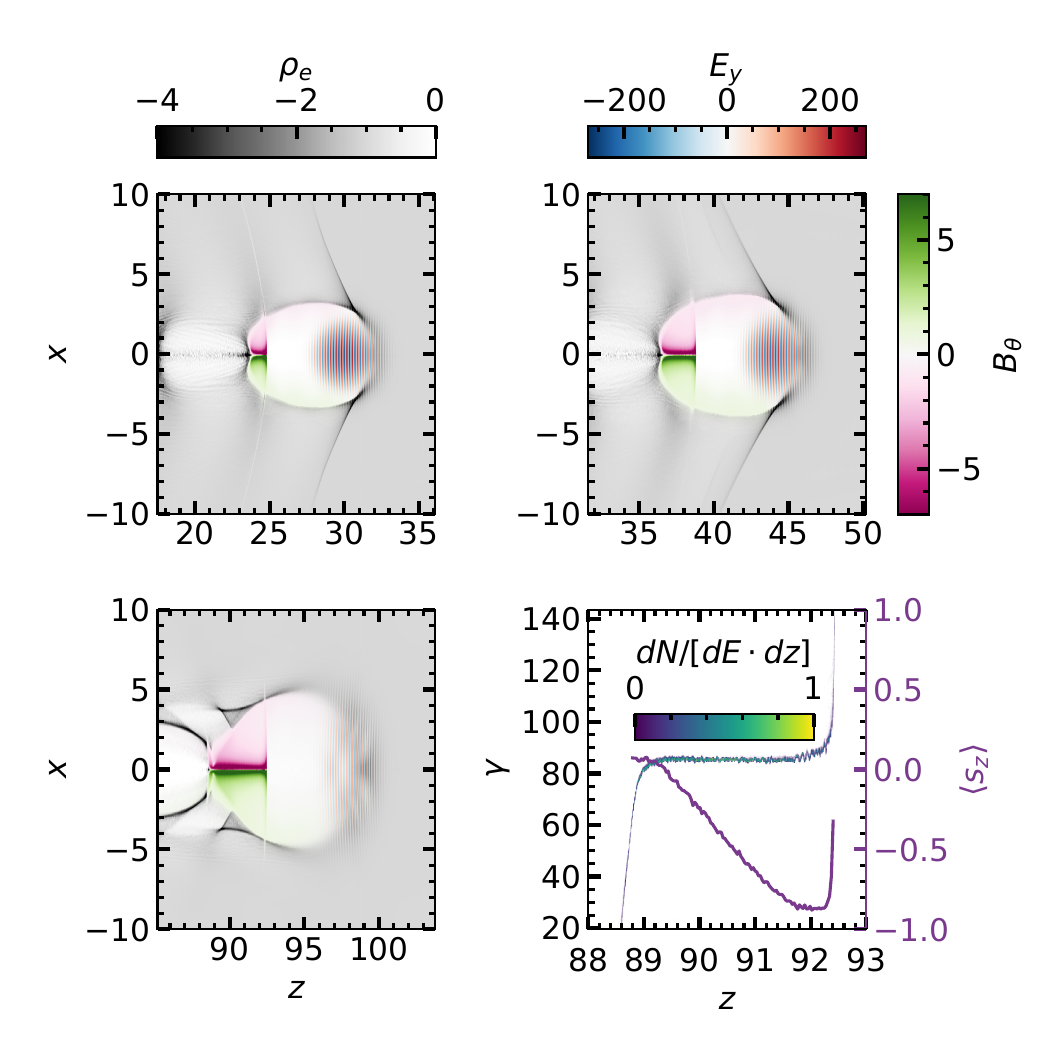}
    \put(16,77){(a)}
    \put(57,77){(b)}
    \put(16,37){(c)}
    \put(57,14){(d)}
    \end{overpic}
    \caption{\label{fig:defocus} Self-defocusing injection
    driven by a Gaussian pulse. (a)--(c) Evolution of the
    plasma electron charge density $\rho_e$, laser electric
    field $E_y$, and azimuthal magnetic field $B_\theta$.
    (d) Normalized longitudinal phase-space density and
    slice-averaged $\langle s_z\rangle$ near the position
    of minimum correlated energy chirp.}
\end{figure}

We first establish a Gaussian reference case in the
self-defocusing injection regime~\cite{WJPRAB2023}
using the quasi-three-dimensional particle-in-cell
code FBPIC~\cite{LEHEcpc2016}. The simulation domain
extends over $26.6\,c/\omega_p$ radially and
$18.6\,c/\omega_p$ longitudinally, discretized into
$256\times2048$ cells. Two azimuthal modes are retained,
with $2$, $4$, and $2$ macroparticles per cell in the
$r$, $\theta$, and $z$ directions, respectively.
The $y$-polarized Gaussian driver has a wavelength of
$800\,\mathrm{nm}$, a normalized amplitude
$a_{0,\mathrm G}=12$, a waist
$w_{0,\mathrm G}=1.6\,c/\omega_p$, and an intensity
full width at half maximum (FWHM) duration of
$2.39\,\omega_p^{-1}$. The plasma consists of a
Gaussian density up-ramp of length $133\,c/\omega_p$
followed by a uniform plateau with density
$n_p=1.148\times10^{-3}n_c
=2\times10^{18}\,\mathrm{cm^{-3}}$, where $n_c$
is the critical density. The laser is focused at
the end of the up-ramp. The plasma electrons are
initially fully polarized along $+z$, with $s_z=1$.
As shown in Figs.~\ref{fig:defocus}(a)--(c), laser
defocusing beyond the focal plane drives transverse
bubble expansion followed by longitudinal elongation.
The backward motion of the bubble rear relative to
the driver reduces the local wake phase velocity,
allowing sheath electrons to be trapped.
At the position of minimum correlated energy chirp
[Fig.~\ref{fig:defocus}(d)], the bunch has a central
energy of $44\,\mathrm{MeV}$, a charge of
$760\,\mathrm{pC}$, and a relative FWHM energy spread
of $1.4\%$. The normalized transverse emittances are
$\varepsilon_{n,x}=0.076\,\mathrm{mm\,mrad}$ and
$\varepsilon_{n,y}=0.166\,\mathrm{mm\,mrad}$.
The bunch polarization,
$P=|\langle\mathbf{s}\rangle|
=\sqrt{\langle s_x\rangle^2+\langle s_y\rangle^2+
\langle s_z\rangle^2}$, is approximately $40\%$.
The longitudinal spin distribution reveals a
pronounced variation along the bunch
[Fig.~\ref{fig:defocus}(d)]. Electrons forming the
bunch head undergo a nearly complete spin reversal.
As the bubble expands, electrons injected into the
tail experience a longer sheath transit and accumulate
additional spin rotation. Consequently,
$|\langle s_z\rangle|$ decreases toward the tail.
Suppressing this additional rotation offers a route
to improving the polarization of high-charge bunches.

We superimpose a weak, phase-coherent LG pulse on
the Gaussian driver. Both pulses have the same
carrier frequency and temporal envelope and are
linearly polarized along $y$. Their cycle-averaged
normalized vector potential squared is
\begin{align}
  \langle a^2\rangle
  =\frac{g^2}{2}\big[
  &a_{0,\mathrm G}^2f_{\mathrm G}^2
  +a_{0,\mathrm{LG}}^2f_{\mathrm{LG}}^2
  \notag\\
  &+2a_{0,\mathrm G}a_{0,\mathrm{LG}}
  f_{\mathrm G}f_{\mathrm{LG}}\cos\Psi
  \big],
\end{align}
where $a_{0,j}$ and $f_j(r,z)$ denote the normalized
amplitude parameter and real spatial profile of mode
$j$, respectively, and $g(z-t)$ is the common
longitudinal envelope. For a common focal plane
at $z_f$ and identical carrier-envelope phases,
the relative phase of the incident pulses is
\begin{align}
  \Psi={}&-m\theta+\chi_{\mathrm G}
  -(2p+|m|+1)\chi_{\mathrm{LG}}
  \notag\\
  &+\frac{k_0r^2}{2}
  \left(\frac{1}{R_{\mathrm{LG}}}
  -\frac{1}{R_{\mathrm G}}\right),
\end{align}
where $p$ and $m$ are the radial index and topological
charge of the LG mode, respectively,
$\chi_j=\arctan[(z-z_f)/z_{R,j}]$,
$k_0$ is the carrier wavenumber, and $z_{R,j}$ and
$R_j$ are the Rayleigh length and wavefront radius
of curvature of each mode.

Within the relativistic ponderomotive approximation,
the cycle-averaged force is
$\mathbf F_p=-\nabla\sqrt{1+\langle a^2\rangle}$.
Since the individual mode intensities are axisymmetric,
the azimuthal force arises entirely from their
interference,
\begin{equation}
  F_\theta=
  -\frac{m a_{0,\mathrm G}a_{0,\mathrm{LG}}
  f_{\mathrm G}f_{\mathrm{LG}}g^2}
  {2r\sqrt{1+\langle a^2\rangle}}\sin\Psi.
\end{equation}
The interference contribution scales linearly with
the LG amplitude to leading order. For $p=0$ and
$m=1$, the interference term near the axis at focus
scales as $r\cos\theta$, producing a finite transverse
force even where the associated torque vanishes.
Away from focus, the relative Gouy phase and wavefront
curvature determine the local orientation of this
dipolar perturbation, modifying the expulsion and
subsequent convergence of sheath electrons.

In the quasistatic approximation, the wake potential
$\psi=\phi-A_z$ satisfies
$\nabla_\perp^2\psi=-(\rho-J_z)$ and
$E_z=-\partial_\xi\psi$, where $\xi=z-t$.
It follows that
\begin{equation}
  \nabla_\perp^2E_z=\partial_\xi(\rho-J_z).
\end{equation}
Decomposing the fields and sources into azimuthal
Fourier harmonics, the $\ell$th component satisfies
\begin{equation}
  \left(\partial_r^2+\frac{1}{r}\partial_r
  -\frac{\ell^2}{r^2}\right)E_z^{(\ell)}
  =\partial_\xi
  \left(\rho^{(\ell)}-J_z^{(\ell)}\right).
\end{equation}
The dipolar perturbation can therefore excite an
$\ell=1$ plasma response, introducing an azimuthal
dependence into the accelerating field through the
redistribution of sheath and injected electrons.
Since $\dot{\gamma}=-\boldsymbol{\beta}\cdot\mathbf E$,
the modified wake structure and electron trajectories
jointly determine the acceleration history and
subsequent spin evolution.

\begin{figure}
    \centering
    \begin{overpic}[width=0.48\textwidth]{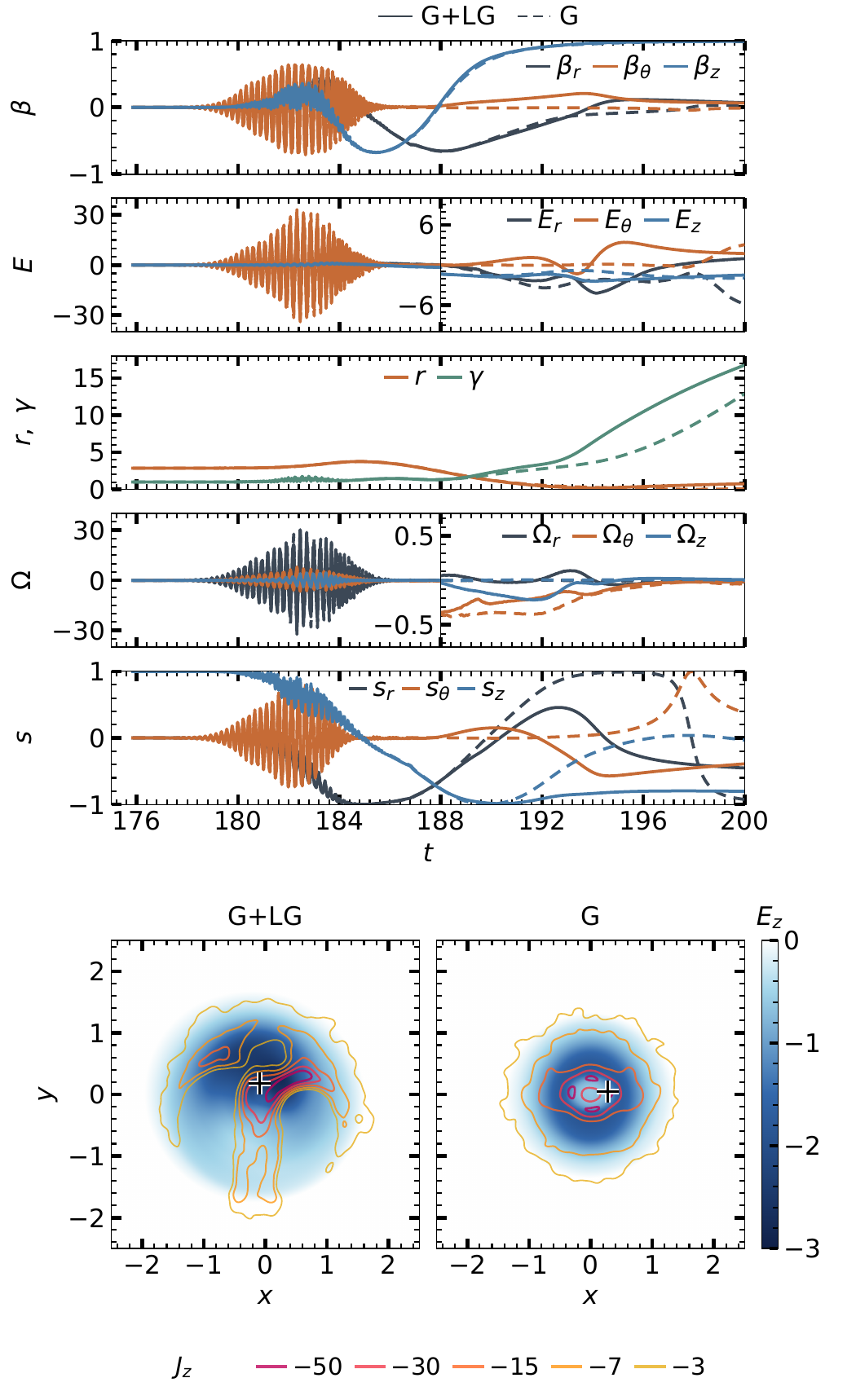}
    \put(9,94){(a)}
    \put(9,83){(b)}
    \put(9,72){(c)}
    \put(9,60.5){(d)}
    \put(9,50){(e)}
    \put(9,30){(f)}
    \put(32,30){(g)}
    \end{overpic}
    \caption{\label{fig:compare_LG} Representative electron
    dynamics with (solid curves) and without (dashed curves)
    the weak LG perturbation. Shown are (a) velocity
    components, (b) electric-field components,
    (c) transverse radius and Lorentz factor,
    (d) spin-precession frequency components, and
    (e) spin components. (f),(g) Transverse distributions
    of $E_z$ (color maps) and $J_z$ (contours) at $t=194$
    with and without the LG pulse, respectively.
    Each slice passes through the tracked electron
    (cross).}
\end{figure}

Figure~\ref{fig:compare_LG} compares the dynamics of
the same representative electron in the Gaussian-only
and Gaussian--LG simulations. The LG pulse has $p=0$,
$m=1$, $w_{0,\mathrm{LG}}=4c/\omega_p$, and
$a_{0,\mathrm{LG}}=0.1$. In both cases, the spin
rotates from $+z$ to nearly $-z$ along the bubble
sheath. The subsequent spin dynamics differ markedly.
With the Gaussian driver alone, the accelerating
field weakens near the axis, surrounded by an annular
region of stronger acceleration
[Fig.~\ref{fig:compare_LG}(g)]. The LG pulse breaks
the approximate azimuthal symmetry of both $J_z$
and $E_z$ [Fig.~\ref{fig:compare_LG}(f)].
The perturbed electron traverses a region of stronger
acceleration, experiencing $E_z\simeq-2.42$ at $t=194$,
compared with $-0.87$ in the Gaussian-only case.
Its Lorentz factor reaches $\gamma\simeq6.33$,
compared with $\gamma\simeq3.62$ without the LG pulse.
The enhanced acceleration and modified transverse
motion alter the subsequent spin precession.
In the Gaussian-only case, $s_r$ becomes positive
while $\Omega_\theta$ remains negative, driving a
sustained increase in $s_z$ according to
Eq.~\eqref{eq:spin}. With the LG pulse,
$|\Omega_\theta|$ decreases earlier, and the evolution
of $s_r$ further limits the increase in $s_z$.
Over $190\leq t\leq200$, the accumulated contribution
$-\int\Omega_\theta s_r\,dt$ decreases from $0.99$
to $0.15$, while the net increase in $s_z$ decreases
from $0.97$ to $0.18$. The spin thus remains closer
to $-z$ during subsequent acceleration.
This suppression of further spin rotation is
particularly pronounced for electrons in the bunch
tail, enhancing the bunch polarization from
approximately $40\%$ to $80\%$.

\begin{figure}
    \centering
    \begin{overpic}[width=0.48\textwidth]{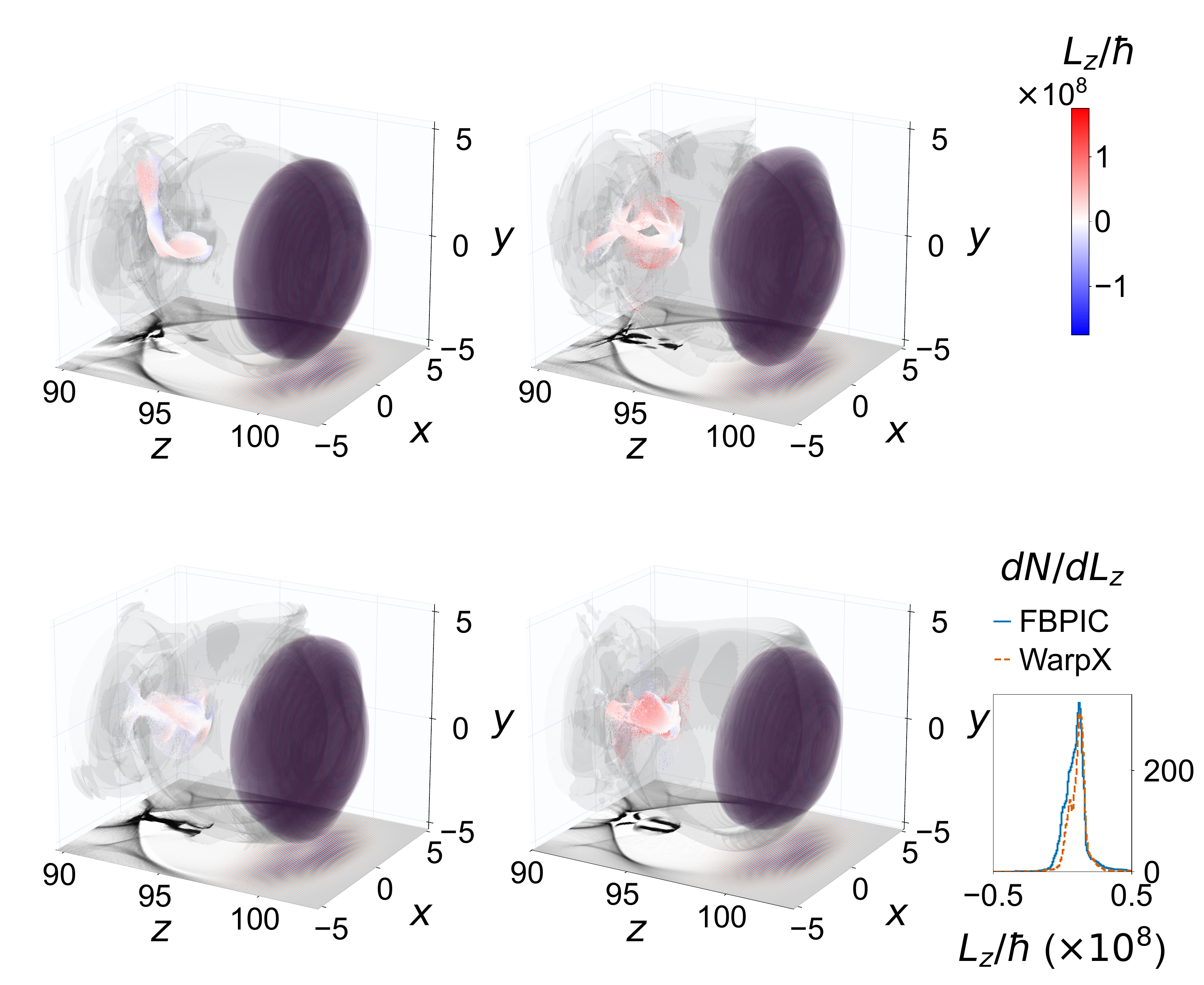}
    \put(10,79){$\rm FBPIC$ $\ m=1$}
    \put(50,79){$\rm FBPIC$ $\ m=2$}
    \put(10,37){$\rm FBPIC$ $\ m=3$}
    \put(50,37){$\rm WarpX\ 3D$ $\ m=2$}
    \end{overpic}
    \caption{\label{fig:fig4} Plasma wake structure,
    laser pulses, and electron OAM distributions for
    $a_{0,\mathrm{LG}}=0.6$ from FBPIC simulations
    with $m=1,2,3$ and a fully three-dimensional
    WarpX~\cite{warpx} simulation with $m=2$.
    The WarpX simulation uses a shorter density
    up-ramp, a $100\times100\times60\,\mu\mathrm{m}^3$
    domain with $512\times512\times1536$ cells,
    and one macroparticle per cell.}
\end{figure}

\begin{figure}
    \centering
    \begin{overpic}[width=0.48\textwidth]
    {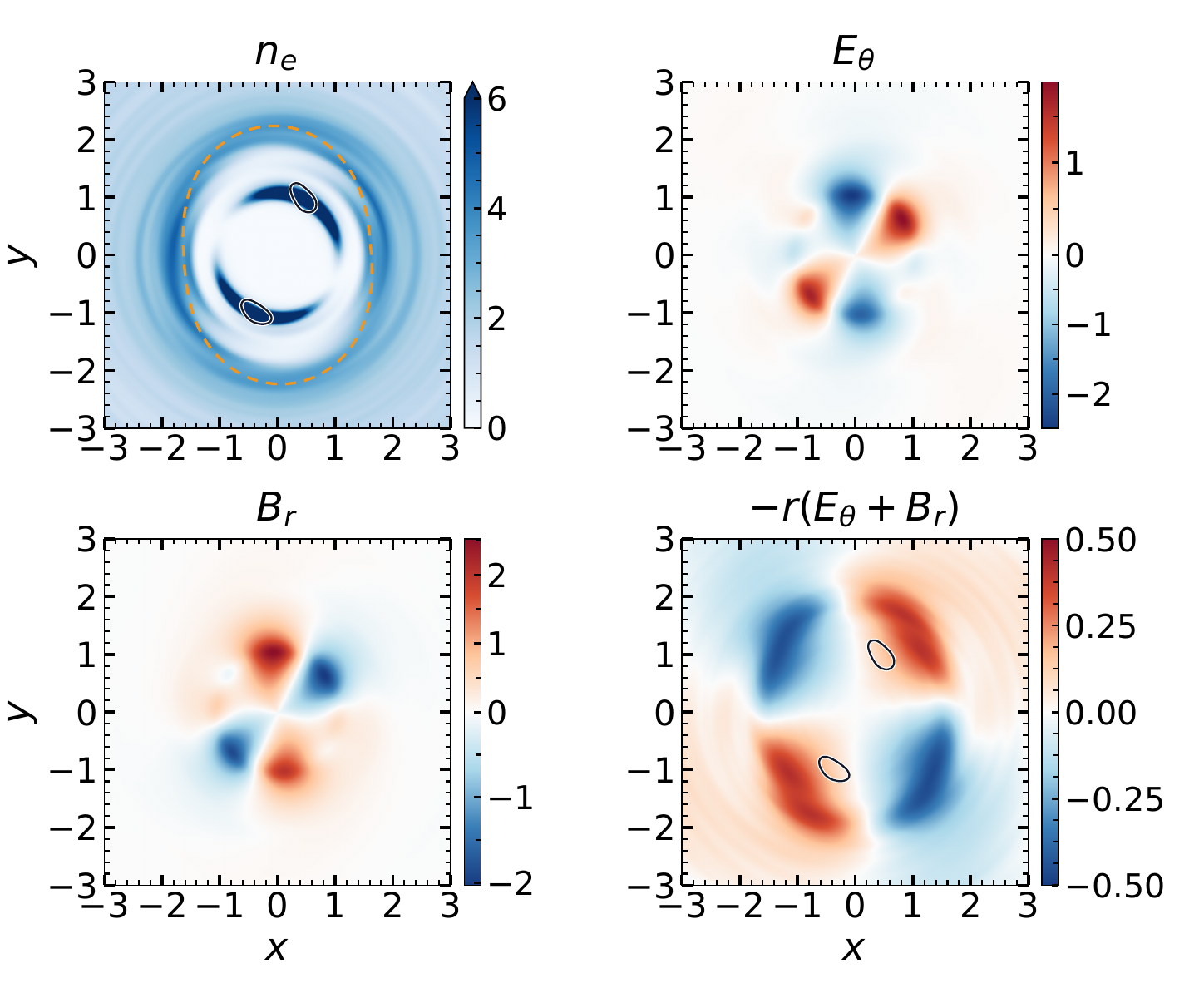}
    \put(10,81){(a)}
    \put(55,81){(b)}
    \put(10,42){(c)}
    \put(55,42){(d)}
    \end{overpic}
    \caption{\label{fig:torque}
    Transverse wakefield structure for $m=2$ and
    $a_{0,\mathrm{LG}}=0.6$ at a longitudinal slice
    $z=38.87$, with the laser pulse centered at
    $z_{\mathrm L}=46$. (a) Electron density $n_e$,
    (b) azimuthal electric field $E_\theta$,
    (c) radial magnetic field $B_r$, and
    (d) approximate torque $-r(E_\theta+B_r)$.
    The orange dashed curve indicates the fitted
    bubble boundary. Black contours mark the
    transverse density distribution of the two
    electron beamlets.}
\end{figure}

The deformation of the bubble introduces an azimuthal
dependence into the wake potential, allowing the
wakefields to exert a torque on sheath electrons
even after the laser pulses have passed.
The mechanical OAM about the propagation axis,
$L_z=\gamma r\beta_\theta$, evolves according to
\begin{align}
  \frac{dL_z}{dt}
  &=-r(E_\theta+\beta_z B_r-\beta_r B_z)
  \notag\\
  &\simeq\frac{\partial\psi}{\partial\theta}
  +r(1-\beta_z)B_r+r\beta_rB_z,
\end{align}
where the second line follows from the quasistatic
relation $E_\theta+B_r\simeq-r^{-1}\partial_\theta\psi$.
The azimuthal variation of the wake potential and
the magnetic forces acting on the converging sheath
electrons both contribute to OAM acquisition.
The symmetry of the wake perturbation depends on
the topological charge. For $p=0$, the interference
potential near the axis at focus scales as
$\delta U_p\propto r^{|m|}\cos(m\theta)$.
For $m=1$, the dipolar perturbation favors a transverse
displacement of the bubble. For $m=2$, the quadrupolar
perturbation $\delta U_p\propto x^2-y^2$ enhances
electron expulsion along one transverse axis and
suppresses it along the other, consistent with the
approximately elliptical bubble in Fig.~\ref{fig:torque}.

For a wake perturbation dominated by the $m$th
azimuthal harmonic,
$\delta\psi=\psi_m(r,\xi)\cos(m\theta+\varphi_m)$,
the corresponding potential gradient is
\begin{equation}
  \frac{\partial\delta\psi}{\partial\theta}
  =-m\psi_m(r,\xi)\sin(m\theta+\varphi_m),
\end{equation}
where $\varphi_m$ is the phase of the wake perturbation.
This torque contribution exhibits $2|m|$ azimuthal
sectors of alternating sign. Electrons traversing
different sectors can therefore acquire opposite
angular momenta. Bubble deformation also modifies
the local trapping conditions, making injection
azimuthally selective. The net OAM consequently
depends on both the accumulated torque and the
relative populations trapped from different sectors.

For $m=1$ and $a_{0,\mathrm{LG}}=0.1$, the injected
bunch carries a mean OAM of
$\langle L_z\rangle\simeq-10^6\hbar$.
Increasing $a_{0,\mathrm{LG}}$ to $0.6$ produces a
single dominant beamlet with predominantly positive
OAM and $\langle L_z\rangle\simeq5\times10^6\hbar$.
For $m=2$ at the same amplitude, two distinct beamlets
emerge, with approximately $90\%$ of the electrons
carrying positive OAM and
$\langle L_z\rangle\simeq10^7\hbar$
[Fig.~\ref{fig:fig4}]. The bunch retains
approximately $35\%$ polarization and a brightness
of $2.5\times10^{14}\,\mathrm{A/m^2/0.1\%BW}$.
The reduced polarization is associated with stronger
depolarization at the bunch head.
The origin of the predominantly positive OAM for
$m=2$ is illustrated in Fig.~\ref{fig:torque}.
The quadrupolar perturbation deforms the bubble
into an approximately elliptical cross section
[Fig.~\ref{fig:torque}(a)]. The azimuthal electric
field $E_\theta$ and radial magnetic field $B_r$
exhibit nearly opposite spatial distributions
[Figs.~\ref{fig:torque}(b) and (c)], resulting in
a quadrupolar torque pattern with alternating signs
[Fig.~\ref{fig:torque}(d)]. This preferential
sampling of positive-torque regions favors the
accumulation of positive OAM during injection.
For $p=0$, the peak intensity of the LG pulse at
focus occurs at
$r_{\mathrm{max}}=w_{0,\mathrm{LG}}\sqrt{|m|/2}$.
Increasing the topological charge shifts the intensity
ring outward, modifying its overlap with the Gaussian
driver and the interaction with sheath electrons.
For $m=3$ and $a_{0,\mathrm{LG}}=0.6$, six distinct
beamlets are observed, while the mean OAM decreases
to approximately $8\times10^5\hbar$.
This nonmonotonic dependence highlights the interplay
between wakefield symmetry and the azimuthal
selectivity of electron injection.

In summary, we have demonstrated optical control of
spin polarization and orbital dynamics in LWFA.
A weak LG perturbation modifies the sheath electron
trajectories and local wakefields, suppressing further
spin rotation following the initial reversal.
The resulting electron bunches reach approximately
$80\%$ polarization while retaining nanocoulomb-level
charge and percent-level energy spread.
At higher LG amplitudes, nonaxisymmetric wakefield
torques and selective injection produce polarized
electron bunches with mean OAM reaching $10^7\hbar$.
These results establish coherent laser interference
as a means of tailoring both the spin and orbital
properties of relativistic electron bunches.

\begin{acknowledgments}
This work was supported by the National Key R\&D Program of China (Grant No. 2025YFF0515000), the Strategic Priority Research Program of the Chinese Academy of Sciences (Grant No. XDB0890200), the National Natural Science Foundation of China (Grant Nos. 12388102, 12225411, 12474349, 12622519, and 12675317), the CAS Project for Young Scientists in Basic Research (Grant No. YSBR060), the CAS Youth Innovation Promotion Association (No. 2022242), the Ningbo Yongjiang Talent Programme (Grant No. 2025A-104-G), Zhangjiang Laboratory, and the New Cornerstone Science Foundation through the XPLORER PRIZE.
\end{acknowledgments}

\bibliography{main}

\providecommand{\noopsort}[1]{}\providecommand{\singleletter}[1]{#1}%
\begin{thebibliography}{32}%
\makeatletter
\providecommand \@ifxundefined [1]{%
 \@ifx{#1\undefined}
}%
\providecommand \@ifnum [1]{%
 \ifnum #1\expandafter \@firstoftwo
 \else \expandafter \@secondoftwo
 \fi
}%
\providecommand \@ifx [1]{%
 \ifx #1\expandafter \@firstoftwo
 \else \expandafter \@secondoftwo
 \fi
}%
\providecommand \natexlab [1]{#1}%
\providecommand \enquote  [1]{``#1''}%
\providecommand \bibnamefont  [1]{#1}%
\providecommand \bibfnamefont [1]{#1}%
\providecommand \citenamefont [1]{#1}%
\providecommand \href@noop [0]{\@secondoftwo}%
\providecommand \href [0]{\begingroup \@sanitize@url \@href}%
\providecommand \@href[1]{\@@startlink{#1}\@@href}%
\providecommand \@@href[1]{\endgroup#1\@@endlink}%
\providecommand \@sanitize@url [0]{\catcode `\\12\catcode `\$12\catcode `\&12\catcode `\#12\catcode `\^12\catcode `\_12\catcode `\%12\relax}%
\providecommand \@@startlink[1]{}%
\providecommand \@@endlink[0]{}%
\providecommand \url  [0]{\begingroup\@sanitize@url \@url }%
\providecommand \@url [1]{\endgroup\@href {#1}{\urlprefix }}%
\providecommand \urlprefix  [0]{URL }%
\providecommand \Eprint [0]{\href }%
\providecommand \doibase [0]{https://doi.org/}%
\providecommand \selectlanguage [0]{\@gobble}%
\providecommand \bibinfo  [0]{\@secondoftwo}%
\providecommand \bibfield  [0]{\@secondoftwo}%
\providecommand \translation [1]{[#1]}%
\providecommand \BibitemOpen [0]{}%
\providecommand \bibitemStop [0]{}%
\providecommand \bibitemNoStop [0]{.\EOS\space}%
\providecommand \EOS [0]{\spacefactor3000\relax}%
\providecommand \BibitemShut  [1]{\csname bibitem#1\endcsname}%
\let\auto@bib@innerbib\@empty
\bibitem [{\citenamefont {Tajima}\ and\ \citenamefont {Dawson}(1979)}]{TTajimaPRL1979}%
  \BibitemOpen
  \bibfield  {author} {\bibinfo {author} {\bibfnamefont {T.}~\bibnamefont {Tajima}}\ and\ \bibinfo {author} {\bibfnamefont {J.~M.}\ \bibnamefont {Dawson}},\ }\bibfield  {title} {\bibinfo {title} {Laser electron accelerator},\ }\href {https://doi.org/10.1103/PhysRevLett.43.267} {\bibfield  {journal} {\bibinfo  {journal} {Phys. Rev. Lett.}\ }\textbf {\bibinfo {volume} {43}},\ \bibinfo {pages} {267} (\bibinfo {year} {1979})}\BibitemShut {NoStop}%
\bibitem [{\citenamefont {Emma}\ \emph {et~al.}(2025)\citenamefont {Emma}, \citenamefont {Majernik}, \citenamefont {Swanson}, \citenamefont {Ariniello}, \citenamefont {Gessner}, \citenamefont {Hessami}, \citenamefont {Hogan}, \citenamefont {Knetsch}, \citenamefont {Larsen}, \citenamefont {Marinelli}, \citenamefont {O'Shea}, \citenamefont {Perez}, \citenamefont {Rajkovic}, \citenamefont {Robles}, \citenamefont {Storey},\ and\ \citenamefont {Yocky}}]{EmmaPRL2025}%
  \BibitemOpen
  \bibfield  {author} {\bibinfo {author} {\bibfnamefont {C.}~\bibnamefont {Emma}}, \bibinfo {author} {\bibfnamefont {N.}~\bibnamefont {Majernik}}, \bibinfo {author} {\bibfnamefont {K.~K.}\ \bibnamefont {Swanson}}, \bibinfo {author} {\bibfnamefont {R.}~\bibnamefont {Ariniello}}, \bibinfo {author} {\bibfnamefont {S.}~\bibnamefont {Gessner}}, \bibinfo {author} {\bibfnamefont {R.}~\bibnamefont {Hessami}}, \bibinfo {author} {\bibfnamefont {M.~J.}\ \bibnamefont {Hogan}}, \bibinfo {author} {\bibfnamefont {A.}~\bibnamefont {Knetsch}}, \bibinfo {author} {\bibfnamefont {K.~A.}\ \bibnamefont {Larsen}}, \bibinfo {author} {\bibfnamefont {A.}~\bibnamefont {Marinelli}}, \bibinfo {author} {\bibfnamefont {B.}~\bibnamefont {O'Shea}}, \bibinfo {author} {\bibfnamefont {S.}~\bibnamefont {Perez}}, \bibinfo {author} {\bibfnamefont {I.}~\bibnamefont {Rajkovic}}, \bibinfo {author} {\bibfnamefont {R.}~\bibnamefont {Robles}}, \bibinfo {author} {\bibfnamefont {D.}~\bibnamefont {Storey}},\ and\ \bibinfo {author} {\bibfnamefont
  {G.}~\bibnamefont {Yocky}},\ }\bibfield  {title} {\bibinfo {title} {Experimental generation of extreme electron beams for advanced accelerator applications},\ }\href {https://doi.org/10.1103/PhysRevLett.134.085001} {\bibfield  {journal} {\bibinfo  {journal} {Phys. Rev. Lett.}\ }\textbf {\bibinfo {volume} {134}},\ \bibinfo {pages} {085001} (\bibinfo {year} {2025})}\BibitemShut {NoStop}%
\bibitem [{\citenamefont {Wang}\ \emph {et~al.}(2021)\citenamefont {Wang}, \citenamefont {Feng}, \citenamefont {Ke}, \citenamefont {Yu}, \citenamefont {Xu}, \citenamefont {Qi}, \citenamefont {Chen}, \citenamefont {Qin}, \citenamefont {Zhang}, \citenamefont {Fang}, \citenamefont {Liu}, \citenamefont {Jiang}, \citenamefont {Wang}, \citenamefont {Wang}, \citenamefont {Yang}, \citenamefont {Wu}, \citenamefont {Leng}, \citenamefont {Liu}, \citenamefont {Li},\ and\ \citenamefont {Xu}}]{Wang-nature2021}%
  \BibitemOpen
  \bibfield  {author} {\bibinfo {author} {\bibfnamefont {W.}~\bibnamefont {Wang}}, \bibinfo {author} {\bibfnamefont {K.}~\bibnamefont {Feng}}, \bibinfo {author} {\bibfnamefont {L.}~\bibnamefont {Ke}}, \bibinfo {author} {\bibfnamefont {C.}~\bibnamefont {Yu}}, \bibinfo {author} {\bibfnamefont {Y.}~\bibnamefont {Xu}}, \bibinfo {author} {\bibfnamefont {R.}~\bibnamefont {Qi}}, \bibinfo {author} {\bibfnamefont {Y.}~\bibnamefont {Chen}}, \bibinfo {author} {\bibfnamefont {Z.}~\bibnamefont {Qin}}, \bibinfo {author} {\bibfnamefont {Z.}~\bibnamefont {Zhang}}, \bibinfo {author} {\bibfnamefont {M.}~\bibnamefont {Fang}}, \bibinfo {author} {\bibfnamefont {J.}~\bibnamefont {Liu}}, \bibinfo {author} {\bibfnamefont {K.}~\bibnamefont {Jiang}}, \bibinfo {author} {\bibfnamefont {H.}~\bibnamefont {Wang}}, \bibinfo {author} {\bibfnamefont {C.}~\bibnamefont {Wang}}, \bibinfo {author} {\bibfnamefont {X.}~\bibnamefont {Yang}}, \bibinfo {author} {\bibfnamefont {F.}~\bibnamefont {Wu}}, \bibinfo {author} {\bibfnamefont {Y.}~\bibnamefont
  {Leng}}, \bibinfo {author} {\bibfnamefont {J.}~\bibnamefont {Liu}}, \bibinfo {author} {\bibfnamefont {R.}~\bibnamefont {Li}},\ and\ \bibinfo {author} {\bibfnamefont {Z.}~\bibnamefont {Xu}},\ }\bibfield  {title} {\bibinfo {title} {Free-electron lasing at 27 nanometres based on a laser wakefield accelerator},\ }\href@noop {} {\bibfield  {journal} {\bibinfo  {journal} {Nature}\ }\textbf {\bibinfo {volume} {595}},\ \bibinfo {pages} {516–520} (\bibinfo {year} {2021})}\BibitemShut {NoStop}%
\bibitem [{\citenamefont {Esarey}\ \emph {et~al.}(2009)\citenamefont {Esarey}, \citenamefont {Schroeder},\ and\ \citenamefont {Leemans}}]{EsareyRMP2009}%
  \BibitemOpen
  \bibfield  {author} {\bibinfo {author} {\bibfnamefont {E.}~\bibnamefont {Esarey}}, \bibinfo {author} {\bibfnamefont {C.~B.}\ \bibnamefont {Schroeder}},\ and\ \bibinfo {author} {\bibfnamefont {W.~P.}\ \bibnamefont {Leemans}},\ }\bibfield  {title} {\bibinfo {title} {Physics of laser-driven plasma-based electron accelerators},\ }\href {https://doi.org/10.1103/RevModPhys.81.1229} {\bibfield  {journal} {\bibinfo  {journal} {Rev. Mod. Phys.}\ }\textbf {\bibinfo {volume} {81}},\ \bibinfo {pages} {1229} (\bibinfo {year} {2009})}\BibitemShut {NoStop}%
\bibitem [{\citenamefont {Reichwein}\ \emph {et~al.}(2025)\citenamefont {Reichwein}, \citenamefont {Gong}, \citenamefont {Zheng}, \citenamefont {Ji}, \citenamefont {Pukhov},\ and\ \citenamefont {Büscher}}]{Reichwein_2025}%
  \BibitemOpen
  \bibfield  {author} {\bibinfo {author} {\bibfnamefont {L.}~\bibnamefont {Reichwein}}, \bibinfo {author} {\bibfnamefont {Z.}~\bibnamefont {Gong}}, \bibinfo {author} {\bibfnamefont {C.}~\bibnamefont {Zheng}}, \bibinfo {author} {\bibfnamefont {L.~L.}\ \bibnamefont {Ji}}, \bibinfo {author} {\bibfnamefont {A.}~\bibnamefont {Pukhov}},\ and\ \bibinfo {author} {\bibfnamefont {M.}~\bibnamefont {Büscher}},\ }\bibfield  {title} {\bibinfo {title} {Plasma acceleration of polarized particle beams},\ }\href {https://doi.org/10.1088/1361-6633/ae1988} {\bibfield  {journal} {\bibinfo  {journal} {Reports on Progress in Physics}\ }\textbf {\bibinfo {volume} {88}},\ \bibinfo {pages} {117001} (\bibinfo {year} {2025})}\BibitemShut {NoStop}%
\bibitem [{\citenamefont {Danielson}\ \emph {et~al.}(2015)\citenamefont {Danielson}, \citenamefont {Dubin}, \citenamefont {Greaves},\ and\ \citenamefont {Surko}}]{Danielson2015}%
  \BibitemOpen
  \bibfield  {author} {\bibinfo {author} {\bibfnamefont {J.~R.}\ \bibnamefont {Danielson}}, \bibinfo {author} {\bibfnamefont {D.~H.~E.}\ \bibnamefont {Dubin}}, \bibinfo {author} {\bibfnamefont {R.~G.}\ \bibnamefont {Greaves}},\ and\ \bibinfo {author} {\bibfnamefont {C.~M.}\ \bibnamefont {Surko}},\ }\bibfield  {title} {\bibinfo {title} {Plasma and trap-based techniques for science with positrons},\ }\href {https://doi.org/10.1103/RevModPhys.87.247} {\bibfield  {journal} {\bibinfo  {journal} {Rev. Mod. Phys.}\ }\textbf {\bibinfo {volume} {87}},\ \bibinfo {pages} {247} (\bibinfo {year} {2015})}\BibitemShut {NoStop}%
\bibitem [{\citenamefont {Shiltsev}\ and\ \citenamefont {Zimmermann}(2021)}]{Shiltsev2021}%
  \BibitemOpen
  \bibfield  {author} {\bibinfo {author} {\bibfnamefont {V.}~\bibnamefont {Shiltsev}}\ and\ \bibinfo {author} {\bibfnamefont {F.}~\bibnamefont {Zimmermann}},\ }\bibfield  {title} {\bibinfo {title} {Modern and future colliders},\ }\href {https://doi.org/10.1103/RevModPhys.93.015006} {\bibfield  {journal} {\bibinfo  {journal} {Rev. Mod. Phys.}\ }\textbf {\bibinfo {volume} {93}},\ \bibinfo {pages} {015006} (\bibinfo {year} {2021})}\BibitemShut {NoStop}%
\bibitem [{\citenamefont {Gong}\ \emph {et~al.}(2021)\citenamefont {Gong}, \citenamefont {Hatsagortsyan},\ and\ \citenamefont {Keitel}}]{Gong2021}%
  \BibitemOpen
  \bibfield  {author} {\bibinfo {author} {\bibfnamefont {Z.}~\bibnamefont {Gong}}, \bibinfo {author} {\bibfnamefont {K.~Z.}\ \bibnamefont {Hatsagortsyan}},\ and\ \bibinfo {author} {\bibfnamefont {C.~H.}\ \bibnamefont {Keitel}},\ }\bibfield  {title} {\bibinfo {title} {Retrieving transient magnetic fields of ultrarelativistic laser plasma via ejected electron polarization},\ }\href {https://doi.org/10.1103/PhysRevLett.127.165002} {\bibfield  {journal} {\bibinfo  {journal} {Phys. Rev. Lett.}\ }\textbf {\bibinfo {volume} {127}},\ \bibinfo {pages} {165002} (\bibinfo {year} {2021})}\BibitemShut {NoStop}%
\bibitem [{\citenamefont {Gong}\ \emph {et~al.}(2023{\natexlab{a}})\citenamefont {Gong}, \citenamefont {Hatsagortsyan},\ and\ \citenamefont {Keitel}}]{Gong2023}%
  \BibitemOpen
  \bibfield  {author} {\bibinfo {author} {\bibfnamefont {Z.}~\bibnamefont {Gong}}, \bibinfo {author} {\bibfnamefont {K.~Z.}\ \bibnamefont {Hatsagortsyan}},\ and\ \bibinfo {author} {\bibfnamefont {C.~H.}\ \bibnamefont {Keitel}},\ }\bibfield  {title} {\bibinfo {title} {Electron polarization in ultrarelativistic plasma current filamentation instabilities},\ }\href {https://doi.org/10.1103/PhysRevLett.130.015101} {\bibfield  {journal} {\bibinfo  {journal} {Phys. Rev. Lett.}\ }\textbf {\bibinfo {volume} {130}},\ \bibinfo {pages} {015101} (\bibinfo {year} {2023}{\natexlab{a}})}\BibitemShut {NoStop}%
\bibitem [{\citenamefont {Sokolov}\ and\ \citenamefont {Ternov}(1967)}]{Sokolov1967}%
  \BibitemOpen
  \bibfield  {author} {\bibinfo {author} {\bibfnamefont {A.~A.}\ \bibnamefont {Sokolov}}\ and\ \bibinfo {author} {\bibfnamefont {I.~M.}\ \bibnamefont {Ternov}},\ }\bibfield  {title} {\bibinfo {title} {Synchrotron radiation},\ }\href {https://doi.org/https://doi.org/10.1007/BF00820300} {\bibfield  {journal} {\bibinfo  {journal} {Sov. Phys. J}\ }\textbf {\bibinfo {volume} {10}},\ \bibinfo {pages} {39–47} (\bibinfo {year} {1967})}\BibitemShut {NoStop}%
\bibitem [{\citenamefont {Sun}\ \emph {et~al.}(2010)\citenamefont {Sun}, \citenamefont {Zhang}, \citenamefont {Li}, \citenamefont {Wu}, \citenamefont {Mikhailov}, \citenamefont {Popov}, \citenamefont {Xu}, \citenamefont {Chao},\ and\ \citenamefont {Wu}}]{SUN2010}%
  \BibitemOpen
  \bibfield  {author} {\bibinfo {author} {\bibfnamefont {C.}~\bibnamefont {Sun}}, \bibinfo {author} {\bibfnamefont {J.}~\bibnamefont {Zhang}}, \bibinfo {author} {\bibfnamefont {J.}~\bibnamefont {Li}}, \bibinfo {author} {\bibfnamefont {W.}~\bibnamefont {Wu}}, \bibinfo {author} {\bibfnamefont {S.}~\bibnamefont {Mikhailov}}, \bibinfo {author} {\bibfnamefont {V.}~\bibnamefont {Popov}}, \bibinfo {author} {\bibfnamefont {H.}~\bibnamefont {Xu}}, \bibinfo {author} {\bibfnamefont {A.}~\bibnamefont {Chao}},\ and\ \bibinfo {author} {\bibfnamefont {Y.}~\bibnamefont {Wu}},\ }\bibfield  {title} {\bibinfo {title} {Polarization measurement of stored electron beam using touschek lifetime},\ }\href {https://doi.org/https://doi.org/10.1016/j.nima.2010.01.034} {\bibfield  {journal} {\bibinfo  {journal} {Nuclear Instruments and Methods in Physics Research Section A: Accelerators, Spectrometers, Detectors and Associated Equipment}\ }\textbf {\bibinfo {volume} {614}},\ \bibinfo {pages} {339} (\bibinfo {year} {2010})}\BibitemShut
  {NoStop}%
\bibitem [{\citenamefont {Hernandez-Garcia}\ \emph {et~al.}(2016)\citenamefont {Hernandez-Garcia}, \citenamefont {Poelker},\ and\ \citenamefont {Hansknecht}}]{Hernandez2016}%
  \BibitemOpen
  \bibfield  {author} {\bibinfo {author} {\bibfnamefont {C.}~\bibnamefont {Hernandez-Garcia}}, \bibinfo {author} {\bibfnamefont {M.}~\bibnamefont {Poelker}},\ and\ \bibinfo {author} {\bibfnamefont {J.}~\bibnamefont {Hansknecht}},\ }\bibfield  {title} {\bibinfo {title} {High voltage studies of inverted-geometry ceramic insulators for a 350 kv dc polarized electron gun},\ }\href {https://doi.org/10.1109/TDEI.2015.005126} {\bibfield  {journal} {\bibinfo  {journal} {IEEE Transactions on Dielectrics and Electrical Insulation}\ }\textbf {\bibinfo {volume} {23}},\ \bibinfo {pages} {418} (\bibinfo {year} {2016})}\BibitemShut {NoStop}%
\bibitem [{\citenamefont {Wen}\ \emph {et~al.}(2019)\citenamefont {Wen}, \citenamefont {Tamburini},\ and\ \citenamefont {Keitel}}]{Wen2016}%
  \BibitemOpen
  \bibfield  {author} {\bibinfo {author} {\bibfnamefont {M.}~\bibnamefont {Wen}}, \bibinfo {author} {\bibfnamefont {M.}~\bibnamefont {Tamburini}},\ and\ \bibinfo {author} {\bibfnamefont {C.~H.}\ \bibnamefont {Keitel}},\ }\bibfield  {title} {\bibinfo {title} {Polarized laser-wakefield-accelerated kiloampere electron beams},\ }\href {https://doi.org/10.1103/PhysRevLett.122.214801} {\bibfield  {journal} {\bibinfo  {journal} {Phys. Rev. Lett.}\ }\textbf {\bibinfo {volume} {122}},\ \bibinfo {pages} {214801} (\bibinfo {year} {2019})}\BibitemShut {NoStop}%
\bibitem [{\citenamefont {Wu}\ \emph {et~al.}(2019)\citenamefont {Wu}, \citenamefont {Ji}, \citenamefont {Geng}, \citenamefont {Yu}, \citenamefont {Wang}, \citenamefont {Feng}, \citenamefont {Guo}, \citenamefont {Wang}, \citenamefont {Qin}, \citenamefont {Yan}, \citenamefont {Zhang}, \citenamefont {Thomas}, \citenamefont {Hützen}, \citenamefont {Büscher}, \citenamefont {Rakitzis}, \citenamefont {Pukhov}, \citenamefont {Shen},\ and\ \citenamefont {Li}}]{Wu_2019}%
  \BibitemOpen
  \bibfield  {author} {\bibinfo {author} {\bibfnamefont {Y.}~\bibnamefont {Wu}}, \bibinfo {author} {\bibfnamefont {L.}~\bibnamefont {Ji}}, \bibinfo {author} {\bibfnamefont {X.}~\bibnamefont {Geng}}, \bibinfo {author} {\bibfnamefont {Q.}~\bibnamefont {Yu}}, \bibinfo {author} {\bibfnamefont {N.}~\bibnamefont {Wang}}, \bibinfo {author} {\bibfnamefont {B.}~\bibnamefont {Feng}}, \bibinfo {author} {\bibfnamefont {Z.}~\bibnamefont {Guo}}, \bibinfo {author} {\bibfnamefont {W.}~\bibnamefont {Wang}}, \bibinfo {author} {\bibfnamefont {C.}~\bibnamefont {Qin}}, \bibinfo {author} {\bibfnamefont {X.}~\bibnamefont {Yan}}, \bibinfo {author} {\bibfnamefont {L.}~\bibnamefont {Zhang}}, \bibinfo {author} {\bibfnamefont {J.}~\bibnamefont {Thomas}}, \bibinfo {author} {\bibfnamefont {A.}~\bibnamefont {Hützen}}, \bibinfo {author} {\bibfnamefont {M.}~\bibnamefont {Büscher}}, \bibinfo {author} {\bibfnamefont {T.~P.}\ \bibnamefont {Rakitzis}}, \bibinfo {author} {\bibfnamefont {A.}~\bibnamefont {Pukhov}}, \bibinfo {author}
  {\bibfnamefont {B.}~\bibnamefont {Shen}},\ and\ \bibinfo {author} {\bibfnamefont {R.}~\bibnamefont {Li}},\ }\bibfield  {title} {\bibinfo {title} {Polarized electron-beam acceleration driven by vortex laser pulses},\ }\href {https://doi.org/10.1088/1367-2630/ab2fd7} {\bibfield  {journal} {\bibinfo  {journal} {New Journal of Physics}\ }\textbf {\bibinfo {volume} {21}},\ \bibinfo {pages} {073052} (\bibinfo {year} {2019})}\BibitemShut {NoStop}%
\bibitem [{\citenamefont {Fan}\ \emph {et~al.}(2022)\citenamefont {Fan}, \citenamefont {Liu}, \citenamefont {Li}, \citenamefont {Qu}, \citenamefont {Yu}, \citenamefont {Kong}, \citenamefont {Weng}, \citenamefont {Chen}, \citenamefont {Büscher}, \citenamefont {Gibbon}, \citenamefont {Kawata},\ and\ \citenamefont {Sheng}}]{Fan_2022}%
  \BibitemOpen
  \bibfield  {author} {\bibinfo {author} {\bibfnamefont {H.~C.}\ \bibnamefont {Fan}}, \bibinfo {author} {\bibfnamefont {X.~Y.}\ \bibnamefont {Liu}}, \bibinfo {author} {\bibfnamefont {X.~F.}\ \bibnamefont {Li}}, \bibinfo {author} {\bibfnamefont {J.~F.}\ \bibnamefont {Qu}}, \bibinfo {author} {\bibfnamefont {Q.}~\bibnamefont {Yu}}, \bibinfo {author} {\bibfnamefont {Q.}~\bibnamefont {Kong}}, \bibinfo {author} {\bibfnamefont {S.~M.}\ \bibnamefont {Weng}}, \bibinfo {author} {\bibfnamefont {M.}~\bibnamefont {Chen}}, \bibinfo {author} {\bibfnamefont {M.}~\bibnamefont {Büscher}}, \bibinfo {author} {\bibfnamefont {P.}~\bibnamefont {Gibbon}}, \bibinfo {author} {\bibfnamefont {S.}~\bibnamefont {Kawata}},\ and\ \bibinfo {author} {\bibfnamefont {Z.~M.}\ \bibnamefont {Sheng}},\ }\bibfield  {title} {\bibinfo {title} {Control of electron beam polarization in the bubble regime of laser-wakefield acceleration},\ }\href {https://doi.org/10.1088/1367-2630/ac8951} {\bibfield  {journal} {\bibinfo  {journal} {New Journal of
  Physics}\ }\textbf {\bibinfo {volume} {24}},\ \bibinfo {pages} {083047} (\bibinfo {year} {2022})}\BibitemShut {NoStop}%
\bibitem [{\citenamefont {Yin}\ \emph {et~al.}(2025)\citenamefont {Yin}, \citenamefont {Li}, \citenamefont {Gu}, \citenamefont {Cao}, \citenamefont {Kong}, \citenamefont {Büscher}, \citenamefont {Weng}, \citenamefont {Chen},\ and\ \citenamefont {Sheng}}]{Yin2025}%
  \BibitemOpen
  \bibfield  {author} {\bibinfo {author} {\bibfnamefont {L.~R.}\ \bibnamefont {Yin}}, \bibinfo {author} {\bibfnamefont {X.~F.}\ \bibnamefont {Li}}, \bibinfo {author} {\bibfnamefont {Y.~J.}\ \bibnamefont {Gu}}, \bibinfo {author} {\bibfnamefont {N.}~\bibnamefont {Cao}}, \bibinfo {author} {\bibfnamefont {Q.}~\bibnamefont {Kong}}, \bibinfo {author} {\bibfnamefont {M.}~\bibnamefont {Büscher}}, \bibinfo {author} {\bibfnamefont {S.~M.}\ \bibnamefont {Weng}}, \bibinfo {author} {\bibfnamefont {M.}~\bibnamefont {Chen}},\ and\ \bibinfo {author} {\bibfnamefont {Z.~M.}\ \bibnamefont {Sheng}},\ }\bibfield  {title} {\bibinfo {title} {Effects of initial spin orientation on the generation of polarized electron beams from laser wakefield acceleration in plasma},\ }\href {https://doi.org/10.1063/5.0279175} {\bibfield  {journal} {\bibinfo  {journal} {Matter and Radiation at Extremes}\ }\textbf {\bibinfo {volume} {11}},\ \bibinfo {pages} {017202} (\bibinfo {year} {2025})}\BibitemShut {NoStop}%
\bibitem [{\citenamefont {Yin}\ \emph {et~al.}(2024)\citenamefont {Yin}, \citenamefont {Li}, \citenamefont {Gu}, \citenamefont {Cao}, \citenamefont {Kong}, \citenamefont {Büscher}, \citenamefont {Weng}, \citenamefont {Chen},\ and\ \citenamefont {Sheng}}]{Yin__2024}%
  \BibitemOpen
  \bibfield  {author} {\bibinfo {author} {\bibfnamefont {L.~R.}\ \bibnamefont {Yin}}, \bibinfo {author} {\bibfnamefont {X.~F.}\ \bibnamefont {Li}}, \bibinfo {author} {\bibfnamefont {Y.~J.}\ \bibnamefont {Gu}}, \bibinfo {author} {\bibfnamefont {N.}~\bibnamefont {Cao}}, \bibinfo {author} {\bibfnamefont {Q.}~\bibnamefont {Kong}}, \bibinfo {author} {\bibfnamefont {M.}~\bibnamefont {Büscher}}, \bibinfo {author} {\bibfnamefont {S.~M.}\ \bibnamefont {Weng}}, \bibinfo {author} {\bibfnamefont {M.}~\bibnamefont {Chen}},\ and\ \bibinfo {author} {\bibfnamefont {Z.~M.}\ \bibnamefont {Sheng}},\ }\bibfield  {title} {\bibinfo {title} {Generation of polarized electron beams through self-injection in the interaction of a laser with a pre-polarized plasma},\ }\href {https://doi.org/10.1017/hpl.2024.7} {\bibfield  {journal} {\bibinfo  {journal} {High Power Laser Science and Engineering}\ }\textbf {\bibinfo {volume} {12}},\ \bibinfo {pages} {e28} (\bibinfo {year} {2024})}\BibitemShut {NoStop}%
\bibitem [{\citenamefont {Gong}\ \emph {et~al.}(2023{\natexlab{b}})\citenamefont {Gong}, \citenamefont {Quin}, \citenamefont {Bohlen}, \citenamefont {Keitel}, \citenamefont {Põder},\ and\ \citenamefont {Tamburini}}]{GongMRE2023}%
  \BibitemOpen
  \bibfield  {author} {\bibinfo {author} {\bibfnamefont {Z.}~\bibnamefont {Gong}}, \bibinfo {author} {\bibfnamefont {M.~J.}\ \bibnamefont {Quin}}, \bibinfo {author} {\bibfnamefont {S.}~\bibnamefont {Bohlen}}, \bibinfo {author} {\bibfnamefont {C.~H.}\ \bibnamefont {Keitel}}, \bibinfo {author} {\bibfnamefont {K.}~\bibnamefont {Põder}},\ and\ \bibinfo {author} {\bibfnamefont {M.}~\bibnamefont {Tamburini}},\ }\bibfield  {title} {\bibinfo {title} {Spin-polarized electron beam generation in the colliding-pulse injection scheme},\ }\href {https://doi.org/10.1063/5.0152382} {\bibfield  {journal} {\bibinfo  {journal} {Matter and Radiation at Extremes}\ }\textbf {\bibinfo {volume} {8}},\ \bibinfo {pages} {064005} (\bibinfo {year} {2023}{\natexlab{b}})}\BibitemShut {NoStop}%
\bibitem [{\citenamefont {Sun}\ \emph {et~al.}(2024)\citenamefont {Sun}, \citenamefont {Zhao}, \citenamefont {Wan}, \citenamefont {Salamin},\ and\ \citenamefont {Li}}]{SunPRL2024}%
  \BibitemOpen
  \bibfield  {author} {\bibinfo {author} {\bibfnamefont {T.}~\bibnamefont {Sun}}, \bibinfo {author} {\bibfnamefont {Q.}~\bibnamefont {Zhao}}, \bibinfo {author} {\bibfnamefont {F.}~\bibnamefont {Wan}}, \bibinfo {author} {\bibfnamefont {Y.~I.}\ \bibnamefont {Salamin}},\ and\ \bibinfo {author} {\bibfnamefont {J.-X.}\ \bibnamefont {Li}},\ }\bibfield  {title} {\bibinfo {title} {Generation of ultrabrilliant polarized attosecond electron bunches via dual-wake injection},\ }\href {https://doi.org/10.1103/PhysRevLett.132.045001} {\bibfield  {journal} {\bibinfo  {journal} {Phys. Rev. Lett.}\ }\textbf {\bibinfo {volume} {132}},\ \bibinfo {pages} {045001} (\bibinfo {year} {2024})}\BibitemShut {NoStop}%
\bibitem [{\citenamefont {Wu}\ \emph {et~al.}(2020)\citenamefont {Wu}, \citenamefont {Ji}, \citenamefont {Geng}, \citenamefont {Thomas}, \citenamefont {B\"uscher}, \citenamefont {Pukhov}, \citenamefont {H\"utzen}, \citenamefont {Zhang}, \citenamefont {Shen},\ and\ \citenamefont {Li}}]{WuPRA2020}%
  \BibitemOpen
  \bibfield  {author} {\bibinfo {author} {\bibfnamefont {Y.}~\bibnamefont {Wu}}, \bibinfo {author} {\bibfnamefont {L.}~\bibnamefont {Ji}}, \bibinfo {author} {\bibfnamefont {X.}~\bibnamefont {Geng}}, \bibinfo {author} {\bibfnamefont {J.}~\bibnamefont {Thomas}}, \bibinfo {author} {\bibfnamefont {M.}~\bibnamefont {B\"uscher}}, \bibinfo {author} {\bibfnamefont {A.}~\bibnamefont {Pukhov}}, \bibinfo {author} {\bibfnamefont {A.}~\bibnamefont {H\"utzen}}, \bibinfo {author} {\bibfnamefont {L.}~\bibnamefont {Zhang}}, \bibinfo {author} {\bibfnamefont {B.}~\bibnamefont {Shen}},\ and\ \bibinfo {author} {\bibfnamefont {R.}~\bibnamefont {Li}},\ }\bibfield  {title} {\bibinfo {title} {Spin filter for polarized electron acceleration in plasma wakefields},\ }\href {https://doi.org/10.1103/PhysRevApplied.13.044064} {\bibfield  {journal} {\bibinfo  {journal} {Phys. Rev. Appl.}\ }\textbf {\bibinfo {volume} {13}},\ \bibinfo {pages} {044064} (\bibinfo {year} {2020})}\BibitemShut {NoStop}%
\bibitem [{\citenamefont {Nie}\ \emph {et~al.}(2021)\citenamefont {Nie}, \citenamefont {Li}, \citenamefont {Morales}, \citenamefont {Patchkovskii}, \citenamefont {Smirnova}, \citenamefont {An}, \citenamefont {Nambu}, \citenamefont {Matteo}, \citenamefont {Marsh}, \citenamefont {Tsung}, \citenamefont {Mori},\ and\ \citenamefont {Joshi}}]{NiePRL2021}%
  \BibitemOpen
  \bibfield  {author} {\bibinfo {author} {\bibfnamefont {Z.}~\bibnamefont {Nie}}, \bibinfo {author} {\bibfnamefont {F.}~\bibnamefont {Li}}, \bibinfo {author} {\bibfnamefont {F.}~\bibnamefont {Morales}}, \bibinfo {author} {\bibfnamefont {S.}~\bibnamefont {Patchkovskii}}, \bibinfo {author} {\bibfnamefont {O.}~\bibnamefont {Smirnova}}, \bibinfo {author} {\bibfnamefont {W.}~\bibnamefont {An}}, \bibinfo {author} {\bibfnamefont {N.}~\bibnamefont {Nambu}}, \bibinfo {author} {\bibfnamefont {D.}~\bibnamefont {Matteo}}, \bibinfo {author} {\bibfnamefont {K.~A.}\ \bibnamefont {Marsh}}, \bibinfo {author} {\bibfnamefont {F.}~\bibnamefont {Tsung}}, \bibinfo {author} {\bibfnamefont {W.~B.}\ \bibnamefont {Mori}},\ and\ \bibinfo {author} {\bibfnamefont {C.}~\bibnamefont {Joshi}},\ }\bibfield  {title} {\bibinfo {title} {In situ generation of high-energy spin-polarized electrons in a beam-driven plasma wakefield accelerator},\ }\href {https://doi.org/10.1103/PhysRevLett.126.054801} {\bibfield  {journal} {\bibinfo  {journal}
  {Phys. Rev. Lett.}\ }\textbf {\bibinfo {volume} {126}},\ \bibinfo {pages} {054801} (\bibinfo {year} {2021})}\BibitemShut {NoStop}%
\bibitem [{\citenamefont {Wang}\ \emph {et~al.}(2023)\citenamefont {Wang}, \citenamefont {Zeng}, \citenamefont {Li}, \citenamefont {Wang},\ and\ \citenamefont {Gao}}]{WJPRAB2023}%
  \BibitemOpen
  \bibfield  {author} {\bibinfo {author} {\bibfnamefont {J.}~\bibnamefont {Wang}}, \bibinfo {author} {\bibfnamefont {M.}~\bibnamefont {Zeng}}, \bibinfo {author} {\bibfnamefont {D.}~\bibnamefont {Li}}, \bibinfo {author} {\bibfnamefont {X.}~\bibnamefont {Wang}},\ and\ \bibinfo {author} {\bibfnamefont {J.}~\bibnamefont {Gao}},\ }\bibfield  {title} {\bibinfo {title} {High quality beam produced by tightly focused laser driven wakefield accelerators},\ }\href {https://doi.org/10.1103/PhysRevAccelBeams.26.091303} {\bibfield  {journal} {\bibinfo  {journal} {Phys. Rev. Accel. Beams}\ }\textbf {\bibinfo {volume} {26}},\ \bibinfo {pages} {091303} (\bibinfo {year} {2023})}\BibitemShut {NoStop}%
\bibitem [{\citenamefont {Vieira}\ and\ \citenamefont {Mendon{\ifmmode \mbox{\c{c}}\else \c{c}\fi{}}a}(2014)}]{VieiraPRL2014}%
  \BibitemOpen
  \bibfield  {author} {\bibinfo {author} {\bibfnamefont {J.}~\bibnamefont {Vieira}}\ and\ \bibinfo {author} {\bibfnamefont {J.~T.}\ \bibnamefont {Mendon{\ifmmode \mbox{\c{c}}\else \c{c}\fi{}}a}},\ }\bibfield  {title} {\bibinfo {title} {Nonlinear laser driven donut wakefields for positron and electron acceleration},\ }\href {https://doi.org/10.1103/PhysRevLett.112.215001} {\bibfield  {journal} {\bibinfo  {journal} {Phys. Rev. Lett.}\ }\textbf {\bibinfo {volume} {112}},\ \bibinfo {pages} {215001} (\bibinfo {year} {2014})}\BibitemShut {NoStop}%
\bibitem [{\citenamefont {Martins}\ \emph {et~al.}(2019)\citenamefont {Martins}, \citenamefont {Vieira}, \citenamefont {Ferri},\ and\ \citenamefont {F{\"u}l{\"o}p}}]{Martins2019}%
  \BibitemOpen
  \bibfield  {author} {\bibinfo {author} {\bibfnamefont {J.~L.}\ \bibnamefont {Martins}}, \bibinfo {author} {\bibfnamefont {J.}~\bibnamefont {Vieira}}, \bibinfo {author} {\bibfnamefont {J.}~\bibnamefont {Ferri}},\ and\ \bibinfo {author} {\bibfnamefont {T.}~\bibnamefont {F{\"u}l{\"o}p}},\ }\bibfield  {title} {\bibinfo {title} {Radiation emission in laser-wakefields driven by structured laser pulses with orbital angular momentum},\ }\href {https://doi.org/10.1038/s41598-019-45474-8} {\bibfield  {journal} {\bibinfo  {journal} {Sci. Rep.}\ }\textbf {\bibinfo {volume} {9}},\ \bibinfo {pages} {9840} (\bibinfo {year} {2019})}\BibitemShut {NoStop}%
\bibitem [{\citenamefont {Vieira}\ \emph {et~al.}(2018)\citenamefont {Vieira}, \citenamefont {Mendon{\ifmmode \mbox{\c{c}}\else \c{c}\fi{}}a},\ and\ \citenamefont {Qu{\'e}r{\'e}}}]{VieiraPRL2018}%
  \BibitemOpen
  \bibfield  {author} {\bibinfo {author} {\bibfnamefont {J.}~\bibnamefont {Vieira}}, \bibinfo {author} {\bibfnamefont {J.~T.}\ \bibnamefont {Mendon{\ifmmode \mbox{\c{c}}\else \c{c}\fi{}}a}},\ and\ \bibinfo {author} {\bibfnamefont {F.}~\bibnamefont {Qu{\'e}r{\'e}}},\ }\bibfield  {title} {\bibinfo {title} {Optical control of the topology of laser-plasma accelerators},\ }\href {https://doi.org/10.1103/PhysRevLett.121.054801} {\bibfield  {journal} {\bibinfo  {journal} {Phys. Rev. Lett.}\ }\textbf {\bibinfo {volume} {121}},\ \bibinfo {pages} {054801} (\bibinfo {year} {2018})}\BibitemShut {NoStop}%
\bibitem [{\citenamefont {Liu}\ \emph {et~al.}(2026)\citenamefont {Liu}, \citenamefont {Zhang}, \citenamefont {Chang}, \citenamefont {Liu}, \citenamefont {Shen},\ and\ \citenamefont {Xu}}]{LiuHPL2026}%
  \BibitemOpen
  \bibfield  {author} {\bibinfo {author} {\bibfnamefont {R.}~\bibnamefont {Liu}}, \bibinfo {author} {\bibfnamefont {X.}~\bibnamefont {Zhang}}, \bibinfo {author} {\bibfnamefont {Y.}~\bibnamefont {Chang}}, \bibinfo {author} {\bibfnamefont {J.}~\bibnamefont {Liu}}, \bibinfo {author} {\bibfnamefont {B.}~\bibnamefont {Shen}},\ and\ \bibinfo {author} {\bibfnamefont {Z.}~\bibnamefont {Xu}},\ }\bibfield  {title} {\bibinfo {title} {Energetic helical electron-bunch generation driven by a light spring wakefield},\ }\href {https://doi.org/10.1017/hpl.2026.10192} {\bibfield  {journal} {\bibinfo  {journal} {High Power Laser Science and Engineering}\ }\textbf {\bibinfo {volume} {14}},\ \bibinfo {pages} {e99} (\bibinfo {year} {2026})}\BibitemShut {NoStop}%
\bibitem [{\citenamefont {Qian}\ \emph {et~al.}(2026)\citenamefont {Qian}, \citenamefont {Li}, \citenamefont {Ma}, \citenamefont {Campbell}, \citenamefont {Chang}, \citenamefont {Denis}, \citenamefont {Ernst}, \citenamefont {Fedosejevs}, \citenamefont {Hou}, \citenamefont {James}, \citenamefont {von~der Leyen}, \citenamefont {Krushelnick}, \citenamefont {Kuranz}, \citenamefont {Longman}, \citenamefont {Maksimchuk}, \citenamefont {Nees}, \citenamefont {Norreys}, \citenamefont {Nutting}, \citenamefont {Ohland}, \citenamefont {Palastro}, \citenamefont {Thomas}, \citenamefont {Timmis}, \citenamefont {Willingale},\ and\ \citenamefont {Burger}}]{Qian2026}%
  \BibitemOpen
  \bibfield  {author} {\bibinfo {author} {\bibfnamefont {Q.}~\bibnamefont {Qian}}, \bibinfo {author} {\bibfnamefont {M.}~\bibnamefont {Li}}, \bibinfo {author} {\bibfnamefont {Y.}~\bibnamefont {Ma}}, \bibinfo {author} {\bibfnamefont {P.~T.}\ \bibnamefont {Campbell}}, \bibinfo {author} {\bibfnamefont {C.-H.}\ \bibnamefont {Chang}}, \bibinfo {author} {\bibfnamefont {E.}~\bibnamefont {Denis}}, \bibinfo {author} {\bibfnamefont {N.}~\bibnamefont {Ernst}}, \bibinfo {author} {\bibfnamefont {R.}~\bibnamefont {Fedosejevs}}, \bibinfo {author} {\bibfnamefont {B.}~\bibnamefont {Hou}}, \bibinfo {author} {\bibfnamefont {A.}~\bibnamefont {James}}, \bibinfo {author} {\bibfnamefont {M.~W.}\ \bibnamefont {von~der Leyen}}, \bibinfo {author} {\bibfnamefont {K.}~\bibnamefont {Krushelnick}}, \bibinfo {author} {\bibfnamefont {C.}~\bibnamefont {Kuranz}}, \bibinfo {author} {\bibfnamefont {A.}~\bibnamefont {Longman}}, \bibinfo {author} {\bibfnamefont {A.}~\bibnamefont {Maksimchuk}}, \bibinfo {author} {\bibfnamefont {J.}~\bibnamefont
  {Nees}}, \bibinfo {author} {\bibfnamefont {P.}~\bibnamefont {Norreys}}, \bibinfo {author} {\bibfnamefont {T.}~\bibnamefont {Nutting}}, \bibinfo {author} {\bibfnamefont {J.~B.}\ \bibnamefont {Ohland}}, \bibinfo {author} {\bibfnamefont {J.}~\bibnamefont {Palastro}}, \bibinfo {author} {\bibfnamefont {A.~G.~R.}\ \bibnamefont {Thomas}}, \bibinfo {author} {\bibfnamefont {R.}~\bibnamefont {Timmis}}, \bibinfo {author} {\bibfnamefont {L.}~\bibnamefont {Willingale}},\ and\ \bibinfo {author} {\bibfnamefont {M.}~\bibnamefont {Burger}},\ }\bibfield  {title} {\bibinfo {title} {Electron dynamics in a wakefield accelerator driven by laser pulses carrying orbital angular momentum},\ }\bibfield  {journal} {\bibinfo  {journal} {arXiv preprint arXiv:2608.15039}\ }\href {https://doi.org/10.48550/arXiv.2608.15039} {10.48550/arXiv.2608.15039} (\bibinfo {year} {2026})\BibitemShut {NoStop}%
\bibitem [{\citenamefont {Mane}\ \emph {et~al.}(2005)\citenamefont {Mane}, \citenamefont {Shatunov},\ and\ \citenamefont {Yokoya}}]{Mane_2005}%
  \BibitemOpen
  \bibfield  {author} {\bibinfo {author} {\bibfnamefont {S.~R.}\ \bibnamefont {Mane}}, \bibinfo {author} {\bibfnamefont {Y.~M.}\ \bibnamefont {Shatunov}},\ and\ \bibinfo {author} {\bibfnamefont {K.}~\bibnamefont {Yokoya}},\ }\bibfield  {title} {\bibinfo {title} {Spin-polarized charged particle beams in high-energy accelerators},\ }\href {https://doi.org/10.1088/0034-4885/68/9/R01} {\bibfield  {journal} {\bibinfo  {journal} {Reports on Progress in Physics}\ }\textbf {\bibinfo {volume} {68}},\ \bibinfo {pages} {1997} (\bibinfo {year} {2005})}\BibitemShut {NoStop}%
\bibitem [{\citenamefont {Liu}\ and\ \citenamefont {Zeng}(2023)}]{LiuPRAB2023}%
  \BibitemOpen
  \bibfield  {author} {\bibinfo {author} {\bibfnamefont {Y.}~\bibnamefont {Liu}}\ and\ \bibinfo {author} {\bibfnamefont {M.}~\bibnamefont {Zeng}},\ }\bibfield  {title} {\bibinfo {title} {Modeling of three-dimensional betatron oscillation and radiation reaction in plasma accelerators},\ }\href {https://doi.org/10.1103/PhysRevAccelBeams.26.031301} {\bibfield  {journal} {\bibinfo  {journal} {Phys. Rev. Accel. Beams}\ }\textbf {\bibinfo {volume} {26}},\ \bibinfo {pages} {031301} (\bibinfo {year} {2023})}\BibitemShut {NoStop}%
\bibitem [{\citenamefont {Guo}\ \emph {et~al.}(2026)\citenamefont {Guo}, \citenamefont {Zeng},\ and\ \citenamefont {Li}}]{Guo_2026}%
  \BibitemOpen
  \bibfield  {author} {\bibinfo {author} {\bibfnamefont {Y.}~\bibnamefont {Guo}}, \bibinfo {author} {\bibfnamefont {M.}~\bibnamefont {Zeng}},\ and\ \bibinfo {author} {\bibfnamefont {D.}~\bibnamefont {Li}},\ }\bibfield  {title} {\bibinfo {title} {Electron spin drift in long-distance plasma wakefield acceleration},\ }\href {https://doi.org/10.1088/1367-2630/ae72bb} {\bibfield  {journal} {\bibinfo  {journal} {New J. Phys.}\ }\textbf {\bibinfo {volume} {28}},\ \bibinfo {pages} {064301} (\bibinfo {year} {2026})}\BibitemShut {NoStop}%
\bibitem [{\citenamefont {Lehe}\ \emph {et~al.}(2016)\citenamefont {Lehe}, \citenamefont {Kirchen}, \citenamefont {Andriyash}, \citenamefont {Godfrey},\ and\ \citenamefont {Vay}}]{LEHEcpc2016}%
  \BibitemOpen
  \bibfield  {author} {\bibinfo {author} {\bibfnamefont {R.}~\bibnamefont {Lehe}}, \bibinfo {author} {\bibfnamefont {M.}~\bibnamefont {Kirchen}}, \bibinfo {author} {\bibfnamefont {I.~A.}\ \bibnamefont {Andriyash}}, \bibinfo {author} {\bibfnamefont {B.~B.}\ \bibnamefont {Godfrey}},\ and\ \bibinfo {author} {\bibfnamefont {J.-L.}\ \bibnamefont {Vay}},\ }\bibfield  {title} {\bibinfo {title} {A spectral, quasi-cylindrical and dispersion-free particle-in-cell algorithm},\ }\href {https://doi.org/https://doi.org/10.1016/j.cpc.2016.02.007} {\bibfield  {journal} {\bibinfo  {journal} {Computer Physics Communications}\ }\textbf {\bibinfo {volume} {203}},\ \bibinfo {pages} {66} (\bibinfo {year} {2016})}\BibitemShut {NoStop}%
\bibitem [{\citenamefont {Vay}\ \emph {et~al.}(2021)\citenamefont {Vay}, \citenamefont {Huebl}, \citenamefont {Almgren}, \citenamefont {Amorim}, \citenamefont {Bell}, \citenamefont {Fedeli}, \citenamefont {Ge}, \citenamefont {Gott}, \citenamefont {Grote}, \citenamefont {Hogan}, \citenamefont {Jambunathan}, \citenamefont {Lehe}, \citenamefont {Myers}, \citenamefont {Ng}, \citenamefont {Rowan}, \citenamefont {Shapoval}, \citenamefont {Thévenet}, \citenamefont {Vincenti}, \citenamefont {Yang}, \citenamefont {Zaïm}, \citenamefont {Zhang}, \citenamefont {Zhao},\ and\ \citenamefont {Zoni}}]{warpx}%
  \BibitemOpen
  \bibfield  {author} {\bibinfo {author} {\bibfnamefont {J.-L.}\ \bibnamefont {Vay}}, \bibinfo {author} {\bibfnamefont {A.}~\bibnamefont {Huebl}}, \bibinfo {author} {\bibfnamefont {A.}~\bibnamefont {Almgren}}, \bibinfo {author} {\bibfnamefont {L.~D.}\ \bibnamefont {Amorim}}, \bibinfo {author} {\bibfnamefont {J.}~\bibnamefont {Bell}}, \bibinfo {author} {\bibfnamefont {L.}~\bibnamefont {Fedeli}}, \bibinfo {author} {\bibfnamefont {L.}~\bibnamefont {Ge}}, \bibinfo {author} {\bibfnamefont {K.}~\bibnamefont {Gott}}, \bibinfo {author} {\bibfnamefont {D.~P.}\ \bibnamefont {Grote}}, \bibinfo {author} {\bibfnamefont {M.}~\bibnamefont {Hogan}}, \bibinfo {author} {\bibfnamefont {R.}~\bibnamefont {Jambunathan}}, \bibinfo {author} {\bibfnamefont {R.}~\bibnamefont {Lehe}}, \bibinfo {author} {\bibfnamefont {A.}~\bibnamefont {Myers}}, \bibinfo {author} {\bibfnamefont {C.}~\bibnamefont {Ng}}, \bibinfo {author} {\bibfnamefont {M.}~\bibnamefont {Rowan}}, \bibinfo {author} {\bibfnamefont {O.}~\bibnamefont {Shapoval}}, \bibinfo
  {author} {\bibfnamefont {M.}~\bibnamefont {Thévenet}}, \bibinfo {author} {\bibfnamefont {H.}~\bibnamefont {Vincenti}}, \bibinfo {author} {\bibfnamefont {E.}~\bibnamefont {Yang}}, \bibinfo {author} {\bibfnamefont {N.}~\bibnamefont {Zaïm}}, \bibinfo {author} {\bibfnamefont {W.}~\bibnamefont {Zhang}}, \bibinfo {author} {\bibfnamefont {Y.}~\bibnamefont {Zhao}},\ and\ \bibinfo {author} {\bibfnamefont {E.}~\bibnamefont {Zoni}},\ }\bibfield  {title} {\bibinfo {title} {Modeling of a chain of three plasma accelerator stages with the warpx electromagnetic pic code on gpus},\ }\href {https://doi.org/10.1063/5.0028512} {\bibfield  {journal} {\bibinfo  {journal} {Physics of Plasmas}\ }\textbf {\bibinfo {volume} {28}},\ \bibinfo {pages} {023105} (\bibinfo {year} {2021})}\BibitemShut {NoStop}%
\end{thebibliography}%

\end{document}